\documentclass[11pt]{article}
\usepackage[a4paper,margin=1in]{geometry}
\usepackage{amsmath,amssymb,amsfonts,amsthm}
\usepackage{bm}
\usepackage{url,xurl}
\usepackage{graphicx}
\usepackage{booktabs}
\usepackage{array}
\usepackage{placeins}
\usepackage{float}
\usepackage{natbib}
\usepackage[colorlinks=true,linkcolor=blue,citecolor=blue,urlcolor=blue]{hyperref}

\newtheorem{assumption}{Assumption}
\newtheorem{proposition}{Proposition}
\newtheorem{theorem}{Theorem}

\newenvironment{keywords}{\par\medskip\noindent\textbf{Keywords:} }{\par\medskip}
\newtheorem{remark}{Remark}
\newcommand{\doi}[1]{doi: \mbox{#1}}
\newenvironment{tabnote}{\par\smallskip\begin{minipage}{\linewidth}\footnotesize}{\end{minipage}}
\hypersetup{
  pdftitle={When Does Observational Data Help? Power and Sample Size Calculation for Combining Randomized Trials and Observational Studies},
  pdfauthor={Bosen Cui, Yuhong Yang, Fan Yang},
  pdfkeywords={Bounded discrepancy; Data integration; Maximin testing; Power analysis; Randomized trial; Sample size calculation.}
}

\title{When Does Observational Data Help?\\Power and Sample Size Calculation for Combining\\Randomized Trials and Observational Studies}
\author{Bosen Cui$^{1}$, 
	Yuhong Yang$^{1,2}$, and Fan Yang$^{1,2,*}$ \\
	$^{1}$Yau Mathematical Sciences Center, Tsinghua University, Beijing, China \\
	\resizebox{\linewidth}{!}{$^{2}$Yanqi Lake Beijing Institute of Mathematical Sciences and Applications, Beijing, China} \\
	\texttt{yangfan1987@tsinghua.edu.cn}}
\date{}
\begin{document}

\begingroup
\setlength{\tabcolsep}{0pt}
\maketitle
\endgroup

\begin{abstract}
Randomized trials are often constrained by cost and restrictive eligibility criteria. Observational studies may provide additional information, but unmeasured confounding and differences in conditional treatment effects across populations may lead to disagreement between the two sources. We develop a power and sample size calculation framework for testing the trial-population average treatment effect by combining randomized and observational data. After accounting for covariate shift, we allow the observational contrast to differ from the trial effect within a prespecified interval. Under a joint normal approximation, we construct a test that maximizes minimum power while controlling type I error over the allowed discrepancy interval, and establish its pointwise asymptotic validity and consistency with estimated covariance components. The power characterization yields both the minimum observational sample size for a fixed trial size and the minimum trial size for a given observational sample size, expressed through interpretable design inputs. We identify when observational data improve minimum power relative to using the trial alone and when no finite observational supplement can attain the target power. Numerical studies, including real-data based simulations, show that the calculated sample sizes achieve target power while maintaining type I error control.
\end{abstract}


\section{Introduction}

{Randomized controlled trials (RCTs) are the gold standard for estimating average treatment effects (ATEs), and sample size calculation to ensure adequate power is central to their design. In practice, the required sample size is often difficult to reach because of cost, slow recruitment and patients' reluctance to be randomized \citep{grant2008minimal,strauss2008adjuvant,young2013effect,park2015trial}. Observational data from electronic health records, insurance claims and registries are increasingly available, often in much larger samples at lower marginal cost. Besides, regulatory agencies such as the  \citet{fda2018framework} and the \citet{ema2024framework} have encouraged using real-world evidence with randomized trials in regulatory decision-making. It is thus natural to ask whether observational data can supply part of the information that a trial needs. Yet such data are neither free nor unlimited: accessing, preparing and outcome ascertainment all entail expense, so the required observational sample size is itself a quantity to be planned.
 Moreover, possible unmeasured confounding and differences between study populations can cause an observational treatment contrast to differ systematically from the trial effect, and this disagreement persists however large the observational sample becomes. Conventional power calculations, which account for sampling variability alone, therefore do not apply. We study power and sample size calculation for testing the trial-population ATE when observational data supplement a randomized trial despite potential disagreement: \textit{when can observational data help a trial attain its target power and, given the sample size of one source, how large must the other be?}}

{In trial planning, this design problem arises in two complementary settings. In the first setting, feasible randomized recruitment falls short of the sample size needed for the trial alone, while observational data on the same treatments are available from routine care. For example, the BEST trial comparing stents with bypass surgery for multivessel coronary disease planned to randomize 1776 patients but stopped at 880 owing to slow recruitment \citep{park2015trial}, whereas a New York State registry of the same condition and treatments identified 34\,819 eligible patients \citep{bangalore2015everolimus}.}
This motivates a prospective question:
\textit{given an attainable trial size that is insufficient for
the desired power, can an observational supplement make up the shortfall, and if so,
how many observational participants are required?}
In the second setting, a substantial observational resource is already available when a randomized comparison is being planned. For example, a Danish registry study examined restarting oral anticoagulation after intracranial haemorrhage among 1752 patients with atrial fibrillation \citep{nielsen2015restarting}.  The subsequent SoSTART pilot trial used this study to inform its sample size calculation and randomized 203 patients in the United Kingdom to start or avoid anticoagulation  \citep{salman2021effects}. This motivates the second prospective question: \textit{given an existing observational sample, how many participants must be randomized to attain the desired power while accounting for possible discrepancies between the observational contrast and the target trial effect?}

Answering either prospective question requires first specifying how to test the trial-population ATE when the observational contrast may disagree with the trial effect. Even after standardization to the trial covariate distribution, unmeasured confounding or differences in conditional treatment effects across populations can leave a persistent discrepancy. Ignoring this discrepancy inflates type I error as the observational sample grows, whereas leaving it completely unrestricted precludes asymptotic efficiency gains over the trial alone \citep{wu2025comparative}. Prior studies, subject-matter knowledge or sensitivity considerations can instead motivate a prespecified interval for the plausible discrepancy. Determining the minimum required sample sizes, and identifying when observational data genuinely help, therefore hinges on constructing a test that controls type I error throughout this discrepancy interval while maximizing worst-case power.

Our work connects two active lines of research. The first combines randomized and observational data to generalize trial findings, improve efficiency, address unmeasured confounding and accommodate differences across sources \citep{lee2023generalizability,yang2023elastic,yang2025fusion,gao2025borrowing}; see
\citet{colnet2024review} and \citet{rosenman2025review} for comprehensive reviews. These methods concern estimation and inference once both samples have been collected, rather than power and sample size design when one or both samples have not yet been collected. The second concerns such calculations, which have mostly been developed for either a randomized trial or an observational study alone, using analytic formulas \citep{wittes2002sample,chow2017sample,branson2024power,liu2026sample,cui2026mediation} or simulation \citep{arnold2011simulation,psioda2019bayesian,qin2024sample}. For designs that combine the two sources, existing work is largely confined to external controls \citep{gao2025designing, zhu2026power}, where the observational data supply only control outcomes, under the assumption that the conditional mean of the control potential outcome is transportable across sources. Our setting differs in two respects. The observational sample contains both treatment groups, allowing its treatment contrast to contribute to inference. Moreover, we do not impose a transportability assumption on this contrast: after standardization to the trial covariate distribution, it may differ from the trial effect, and we assume only that the discrepancy lies within a prespecified interval.

We make two main contributions that together answer when and to what extent observational data can help. First, under a joint normal approximation, we derive a test for the trial-population ATE that maximizes minimum power over the allowed discrepancies and treatment effects at or above a prespecified clinically meaningful threshold, among all tests controlling type I error throughout the discrepancy interval. We also establish pointwise asymptotic validity and consistency of the implemented test with estimated covariance components. Second, we invert this worst-case power characterization to obtain, in closed form, the minimum sample size of either source given that of the other. To apply these calculations at the planning stage, we calibrate the underlying covariance components through a Gaussian working approximation from interpretable design inputs describing outcome variability, treatment allocation, covariate and treatment overlap, and the heterogeneity and association of conditional contrasts across sources. With the trial size fixed, the results distinguish when the trial alone suffices, when a finite observational supplement attains the target, and when no finite supplement can do so. With the observational size fixed, they give the number of participants who must still be randomized: this never exceeds the trial-only requirement, but it approaches a positive limit as the observational sample grows, because of uncertainty from standardization over trial covariates. Observational data can therefore reduce randomized recruitment but cannot replace it.

\section{Power Design under bounded discrepancy}
\label{sec:main-setup}
\label{sec:main-design}

\subsection{Target estimand and discrepancy restriction}

We consider a superpopulation with source indicator \(S\in\{0,1\}\),
where \(S=1\) denotes the randomized trial and \(S=0\) the observational study. For each unit, $X$ denotes baseline covariates, \(A\in\{0,1\}\) the treatment, and \(Y\) the observed outcome. Let \(Y(a)\) denote the potential outcome under treatment \(a\). Our target is the ATE in the trial population,
$$
\tau_R=E\{Y(1)-Y(0)\mid S=1\}.
$$
Let \(P_s\) denote the distribution of \(O=(X,A,Y)\) conditional on \(S=s\), and let \(P_s^X\) denote its covariate distribution. We observe two independent samples,
$
\mathcal D_R=\{O_{1i}=(X_{1i},A_{1i},Y_{1i})\}_{i=1}^{n},
\mathcal D_O=\{O_{0j}=(X_{0j},A_{0j},Y_{0j})\}_{j=1}^{m},
$
comprising independent and identically distributed observations from \(P_1\) and \(P_0\), respectively. Define the observational treatment propensity by \(e_0(x)=\operatorname{pr}(A=1\mid X=x,S=0)\).

\begin{assumption}[Consistency, trial randomization and overlap]
\label{ass:identification}
Throughout, we assume that (i) for each \(a\in\{0,1\}\), \(Y=Y(a)\)
almost surely on \(\{A=a\}\); (ii) in the trial,
\(A\perp\!\!\!\perp\{Y(0),Y(1)\}\mid X,S=1\), with known allocation
probability \(\operatorname{pr}(A=1\mid X,S=1)=\pi_R\in[\varepsilon,1-\varepsilon]\)
for some \(\varepsilon>0\); and (iii) in the observational study, \(0<e_0(x)<1\) for
\(P_0^X\)-almost every \(x\), and \(P_1^X\ll P_0^X\).
\end{assumption}

For \(s,a\in\{0,1\}\), define the outcome regression $\mu_{sa}(x)
=
E(Y\mid A=a,X=x,S=s)
=
E\{Y(a)\mid A=a,X=x,S=s\}$, where the second equality follows from consistency. Define the conditional contrasts \(\tau_R(x)=\mu_{11}(x)-\mu_{10}(x)\) and
\(\tau_O(x)=\mu_{01}(x)-\mu_{00}(x)\). Trial randomization identifies
\(\tau_R=E\{\tau_R(X)\mid S=1\}\). We standardize the observational contrast to
the {trial} covariate distribution, defining
\(\tau_O=E\{\tau_O(X)\mid S=1\}\). Assumption \ref{ass:identification} does not impose strong ignorability in the observational study, so $\tau_O(x)$ need not represent a conditional causal effect. The condition \(P_1^X\ll P_0^X\), together with observational treatment positivity, ensures that the observational outcome regressions are defined over the trial covariate support. We write \(r(x)=(dP_1^X/dP_0^X)(x)\) for the density ratio that reweights the observational covariate distribution to that of the trial.
Standardization accounts for differences in the marginal distribution of measured covariates, but potential unmeasured treatment confounding
in the observational study and differences in conditional treatment effects across
sources can still cause \(\tau_O\) to differ from \(\tau_R\).

To see the contributions of these two sources of discrepancy, let
\(\tau_O^*=E[E\{Y(1)-Y(0)\mid X,S=0\}\mid S=1]\) denote the observational population's conditional
causal effect averaged over the trial covariate distribution. The total
discrepancy can be decomposed as
\[
b=\tau_O-\tau_R
  =(\tau_O-\tau_O^*)+(\tau_O^*-\tau_R).
\]
The first component, \(\tau_O-\tau_O^*\), measures the average discrepancy
attributable to treatment confounding in the observational study. It vanishes under
strong ignorability in observational study,
\mbox{\(A\perp\!\!\!\perp\{Y(0),Y(1)\}\mid X,S=0\)}. The second component,
\(\tau_O^*-\tau_R\), measures the average difference in conditional
causal effects across sources. It vanishes under conditional treatment effect transportability, namely
\(E\{Y(1)-Y(0)\mid X,S=0\}=E\{Y(1)-Y(0)\mid X,S=1\}\) on the trial
covariate support. Assumption~\ref{ass:identification} requires neither condition.  Although \(\tau_O^*\) and the two components
are generally not separately identifiable, their sum \(b\) is identifiable
from the two observed data distributions.

Identification of \(b\), however,  does not itself ensure that observational data improve inference about $\tau_R$. A related
efficiency benchmark is provided by \citet{wu2025comparative}. Under overlap and equality of the conditional joint distributions of potential outcomes across populations, with treatment ignorability imposed only in the trial, they show that adding an observational sample leaves the semiparametric efficiency bound for the trial-population ATE unchanged from that based on the RCT alone. Their result highlights the need for additional restrictions linking the observational contrast to the trial effect. Intuitively, when \(b\) is unrestricted, any observational treatment contrast is compatible with a zero trial effect, because the contrast can be explained entirely by the discrepancy.

In prospective study planning, previous studies or subject-matter knowledge may provide information about the plausible magnitude and direction of this discrepancy, even though the exact discrepancy is unknown. We incorporate such information through the restriction,
\(b\in\mathcal B=[\underline b,\overline b]\), where the interval is specified
before analysis.  For each value of \(\tau_R\), it
implies
\(\tau_O\in[\tau_R+\underline b,\tau_R+\overline b]\). It therefore limits the observational contrasts allowed under both the null and alternative hypotheses, entering both type I error calibration and the calculation of minimum power.

\subsection{Optimal test under bounded discrepancy}
\label{sec:estimation-details}
\label{sec:optimal-test}
For a prespecified discrepancy interval \(\mathcal B=[\underline b,\overline b]\) and a clinically relevant effect \(\Delta>0\), we seek a test of \(H_0:\tau_R=0\) that controls type I error at level \(\alpha\) for every \(b\in\mathcal B\) and maximizes the minimum power over \(\tau_R\ge\Delta\) and \(b\in\mathcal B\). We construct the test using joint estimators of the trial effect
\(\tau_R\) and the trial-standardized observational contrast
\(\tau_O\).

Write \(\mathbb P_n^R f=n^{-1}\sum_{i=1}^n f(O_{1i})\)
and \(\mathbb P_m^O f=m^{-1}\sum_{j=1}^m f(O_{0j})\). Consider the augmented inverse probability weighted (AIPW) estimators
\[
\widehat\tau_R=\mathbb P_n^R\left[
\widehat\mu_{11}(X)-\widehat\mu_{10}(X)
+\frac{A}{\pi_R}\{Y-\widehat\mu_{11}(X)\}
-\frac{1-A}{1-\pi_R}\{Y-\widehat\mu_{10}(X)\}\right]
\]
and
\[
\widehat\tau_O=\mathbb P_n^R\{\widehat\mu_{01}(X)-\widehat\mu_{00}(X)\}
+\mathbb P_m^O\left[\widehat r(X)\left\{
\frac{A}{\widehat e_0(X)}\{Y-\widehat\mu_{01}(X)\}
-\frac{1-A}{1-\widehat e_0(X)}\{Y-\widehat\mu_{00}(X)\}\right\}\right].
\]
Here, hats denote nuisance estimates obtained using fixed-dimensional parametric models fitted to the full samples or machine learning methods with cross-fitting, subject to the regularity conditions in Section~S1.1
of the Supplementary Material. The estimator $\widehat{\tau}_O$ combines standardization over trial covariates
with weighted residual augmentation, a structure also used for
transporting trial findings \citep{dahabreh2020extending}.
Its estimand is the standardized observational contrast \(\tau_O\), which may differ from the trial
effect.

To describe the joint asymptotic distribution, define
\[
\begin{aligned}
	\phi_R(O_1)
	&=\frac{A}{\pi_R}\{Y-\mu_{11}(X)\}
	-\frac{1-A}{1-\pi_R}\{Y-\mu_{10}(X)\}
	+\tau_R(X)-\tau_R,\\
	\psi_O(O_0)
	&=r(X)\left[
	\frac{A}{e_0(X)}\{Y-\mu_{01}(X)\}
	-\frac{1-A}{1-e_0(X)}\{Y-\mu_{00}(X)\}
	\right].
\end{aligned}
\]
Here, \(\phi_R\) is the influence function for the trial ATE, and $\psi_O$ is the weighted residual contribution from the observational sample. Writing \(E_s\), \(\operatorname{var}_s\) and \(\operatorname{cov}_s\) for expectation, variance and covariance under \(P_s\), define \(V_R=E_1(\phi_R^2)\), \(V_O=E_0(\psi_O^2)\),
\(V_T=\operatorname{var}_1\{\tau_O(X)\}\) and
\(C_T=\operatorname{cov}_1\{\tau_R(X),\tau_O(X)\}\).

\begin{proposition}[Joint asymptotic distribution and covariance estimation]
\label{prop:joint-if}
Under Assumptions~\ref{ass:identification} and~S1 in the Supplementary Material, as $n, m\to\infty$ with \(n/m\to\rho\in[0,\infty)\)
\[
n^{1/2}\begin{pmatrix}\widehat\tau_R-\tau_R\\\widehat\tau_O-\tau_O\end{pmatrix}
\rightsquigarrow N_2\!\left\{0,
\begin{pmatrix}V_R&C_T\\C_T&V_T+\rho V_O\end{pmatrix}\right\}.
\]
The limiting distribution may be degenerate. The corresponding covariance matrix in the joint normal approximation to \((\widehat\tau_R,\widehat\tau_O)^{\mathrm T}\) is
\[
\Sigma_{n,m}=
\begin{pmatrix}
	V_R/n&C_T/n\\
	C_T/n&V_T/n+V_O/m
\end{pmatrix}.
\]
 The empirical covariance
components satisfy
\[
(\widehat V_R,\widehat V_T,\widehat V_O,\widehat C_T)
\xrightarrow{p}(V_R,V_T,V_O,C_T).
\]
\end{proposition}

Although the two samples are independent, both estimators use trial
covariates. This shared dependence produces the covariance \(C_T/n\), while averaging the observational conditional contrast over trial covariates contributes \(V_T/n\) to the variance of $\widehat\tau_O$. Increasing the observational sample size reduces the component \(V_O/m\), but does not reduce these contributions from the trial sample. The asymptotic expansions, covariance estimators and proof are given in Section~S1.1 of the Supplementary Material.

For test construction and power calculations, we use the joint normal
approximation
\begin{equation} \label{eq:joint-normal}
	Z=(Z_R,Z_O)^{\mathrm T}
	\sim N_2\{(\tau_R,\tau_R+b)^{\mathrm T},\Sigma_{n,m}\},
\end{equation}
where \(\Sigma_{n,m}\) is defined in
Proposition~\ref{prop:joint-if}. For this construction, we treat \(\Sigma_{n,m}\) as known and positive definite, with its components held fixed as \(\tau_R\) and \(b\) vary. This common covariance holds when varying \(\tau_R\) and \(b\) changes only the levels of the conditional contrasts, while the covariate distributions, treatment-assignment mechanisms and conditional residual variances remain fixed, as in the calibration models of Section \ref{sec:design-inputs}. More generally, a common covariance is a working approximation for planning.

To isolate the information in the observational contrast that is independent of the trial contrast, define
$\kappa_C=\frac{C_T}{V_R}$ and $V_\perp=V_T-\frac{C_T^2}{V_R}\ge0.$ Under the normal model, \(Z_O-\kappa_CZ_R\) is independent of \(Z_R\), with
$Z_O-\kappa_CZ_R
\sim N\!\left\{(1-\kappa_C)\tau_R+b,\,
\frac{V_O}{m}+\frac{V_\perp}{n}\right\}.
$ This invertible transformation from \(Z\) to \((Z_R, Z_O-\kappa_CZ_R)^{\mathrm T}\) retains all information in \(Z\) and separates it into two independent contrasts. The trial contrast has mean \(\tau_R\), while the transformed observational contrast has a mean that depends on both \(\tau_R\) and the discrepancy \(b\). A positive trial effect can shift the latter mean upward or downward, depending on whether \(\kappa_C<1\) or \(\kappa_C>1\).

Let \(W=\overline b-\underline b\) and define $q_C=\{|1-\kappa_C|\Delta-W\}_+,$
where \(x_+=\max(x,0)\). As explained below, \(q_C\) is the smallest separation between the null and design-alternative means of the transformed observational contrast after allowing the discrepancy to vary over \(\mathcal B\) under both hypotheses. Let \(\Phi\) denote the standard normal distribution function and \(z_p=\Phi^{-1}(p)\).

\begin{theorem}[Optimal test under bounded discrepancy]
\label{lem:hybrid-test}
Under the specified joint normal model (\ref{eq:joint-normal}), define
\[
D_{\mathcal B}^2=\frac{n\Delta^2}{V_R}
+\frac{q_C^2}{V_O/m+V_\perp/n}.
\]
For \(q_C>0\), set \(b_0^*=\overline b\) if \(\kappa_C<1\) and
\(b_0^*=\underline b\) if \(\kappa_C>1\); for \(q_C=0\), take any
\(b_0^*\in\mathcal B\). Define
\begin{equation}
\label{eq:hybrid-test}
T_{n,m}=\frac{1}{D_{\mathcal B}}
\left\{\frac{n\Delta}{V_R}Z_R+
\frac{\operatorname{sgn}(1-\kappa_C)q_C}{V_O/m+V_\perp/n}
(Z_O-\kappa_CZ_R-b_0^*)\right\}.
\end{equation}
The test \(\varphi^*(Z)=\mathbf 1\{T_{n,m}>z_{1-\alpha}\}\) has size
\(\alpha\), that is, $\sup_{\substack{\tau_R=0\\b\in\mathcal B}}
E_{\tau_R,b}\{\varphi^*(Z)\}=\alpha$, and satisfies
\[
\inf_{\substack{\tau_R\ge\Delta\\b\in\mathcal B}}
E_{\tau_R,b}\{\varphi^*(Z)\}
=\sup_{\varphi:\,\sup_{b\in\mathcal B}E_{0,b}\{\varphi(Z)\}\le\alpha}
\inf_{\substack{\tau_R\ge\Delta\\b\in\mathcal B}}
E_{\tau_R,b}\{\varphi(Z)\}
=\Phi(D_{\mathcal B}-z_{1-\alpha}),
\]
where the supremum is over all measurable, possibly randomized tests
\(\varphi:\mathbb R^2\to[0,1]\), and expectations are taken under the
specified normal distribution.
\end{theorem}

To explain the construction and optimality of the test, we outline the main argument here. By the Neyman–Pearson lemma, for a Gaussian null–alternative pair with a common covariance matrix, the most powerful level-\(\alpha\) test has power \(\Phi(d-z_{1-\alpha})\), where \(d\) is the Mahalanobis distance between their means. A smaller distance therefore means that the distributions are harder to distinguish. Any test controlling type I error throughout the null class must also be valid at the null distribution in this pair, so its minimum power cannot exceed this Neyman–Pearson power. Finding the pair with the smallest Mahalanobis distance gives the tightest such upper bound.

To find this pair, consider an arbitrary alternative \(\tau_R\ge\Delta\). The possible means of the transformed observational contrast under the null and alternative are
$[\underline b,\overline b]$ and $[(1-\kappa_C)\tau_R+\underline b,\,
 (1-\kappa_C)\tau_R+\overline b]$, respectively.
Their smallest absolute separation is \(\{|1-\kappa_C|\tau_R-W\}_+\), since the discrepancy values in the two distributions can differ by up to \(W\). The trial contrast has mean separation \(\tau_R\). Independence of the two contrasts makes the squared Mahalanobis distance the sum of their squared mean separations divided by their variances. After minimizing over the discrepancies, this gives $\frac{n\tau_R^2}{V_R}
+
\frac{\{|1-\kappa_C|\tau_R-W\}_+^2}
{V_O/m+V_\perp/n}$. The first term is strictly increasing in \(\tau_R>0\), and the second is nondecreasing. Hence, the closest alternative occurs at \(\tau_R=\Delta\), yielding the minimum squared distance \(D_{\mathcal B}^2\) and the power bound \(\Phi(D_{\mathcal B}-z_{1-\alpha})\).

It remains to show that the proposed test controls type I error throughout the null class and attains this upper bound on minimum power. The proposed test is the likelihood-ratio test for the closest pair. Convexity of the null and alternative mean sets ensures that this pair is least favorable for the test: its largest null rejection probability is \(\alpha\), and its smallest alternative rejection probability is \(\Phi(D_{\mathcal B}-z_{1-\alpha})\). The test therefore attains the upper bound and is maximin. This construction connects the result to classical minimax testing and Gaussian testing between convex mean sets \citep{huber1973minimax, armstrong2018optimal}. The full proof is given in Section~S1.2 of the Supplementary Material.

Under the specified joint normal model, the maximin test guarantees minimum power no lower than that of the trial-only test. This follows from the decomposition of \(D_{\mathcal B}^2\): the first term is the squared separation supplied by the trial alone, while the nonnegative second term represents the additional separation after accounting for the allowed discrepancy. When \(q_C=0\), the discrepancy can completely mask the additional observational signal at the design effect, and the optimal test reduces to the trial-only test. When \(q_C>0\), some separation remains, and incorporating the observational contrast strictly increases minimum power. In this case, the factor \(\operatorname{sgn}(1-\kappa_C)\) in \(T_{n,m}\) determines the direction of the observational contribution. If \(\kappa_C>1\), a positive trial effect shifts the transformed contrast downward, so its weight is negative and smaller values increase the test statistic. The emphasis on minimum power is essential to this optimality result. A uniformly most powerful test would maximize power at every alternative in the specified class. Under the specified normal model, such a uniformly most powerful level-\(\alpha\) test exists if and only if \(W=0\) or \(\kappa_C=1\), in which case it coincides with the test in Theorem \ref{lem:hybrid-test}. The proof is given in Corollary~S1 of the Supplementary Material.

In the external-control setting, \citet{yi2023testing}  jointly calibrate a trial-only test and a bias-adjusted test incorporating external controls, controlling type I error under a specified bias bound but potentially incurring a small power loss relative to the trial-only test through multiplicity adjustment. By contrast, under the specified joint normal model, our test maximizes minimum power over all level-\(\alpha\) tests and guarantees minimum power no lower than that of the trial-only test.

The Gaussian optimality result treats the covariance components as known. To implement the test, replace \(Z\) by \((\widehat\tau_R,\widehat\tau_O)^{\mathrm T}\) and the covariance components by their empirical estimates, keeping \(\Delta\) and \(\mathcal B\) fixed. Applying these substitutions throughout \(T_{n,m}\) gives \(\widehat T_{n,m}\). The implemented test rejects when \(\widehat T_{n,m}>z_{1-\alpha}\). The following proposition establishes its pointwise asymptotic validity and consistency. The proof is given in Section~S1.3
of the Supplementary Material.

\begin{proposition}[Asymptotic validity and consistency]
\label{prop:attainability}
Under Assumptions~\ref{ass:identification} and~S1 in the Supplementary Material, as $n, m\to\infty$ with \(n/m\to\rho\in[0,\infty)\), \(V_R>0\), \(V_O>0\) and
\(V_\perp+\rho V_O>0\). Keep \(\Delta>0\) and \(\mathcal B\) fixed.
At every fixed data-generating distribution satisfying \(\tau_R=0\)
and \(b\in\mathcal B\),
\[
\limsup_{n,m\to\infty}
\operatorname{pr}(\widehat T_{n,m}>z_{1-\alpha})\le\alpha.
\]
At every fixed data-generating distribution satisfying
\(\tau_R\ge\Delta\) and \(b\in\mathcal B\),
\[
\lim_{n,m\to\infty}
\operatorname{pr}(\widehat T_{n,m}>z_{1-\alpha})=1.
\]
\end{proposition}

\subsection{Power and sample size requirements}
\label{sec:power-requirements}
The minimum power in
Theorem~\ref{lem:hybrid-test}
provides the criterion for prospective sample size calculations.
For target minimum power $1-\beta \in (\alpha,1)$,
the proposed test with sample sizes \(n,m\) attains the target under the joint normal approximation if and only if
\begin{equation}
\label{eq:design-power-criterion}
\frac{n\Delta^2}{V_R}
+\frac{q_C^2}{V_O/m+V_\perp/n}
\ge(z_{1-\alpha}+z_{1-\beta})^2.
\end{equation}
By Theorem~\ref{lem:hybrid-test}, no level-\(\alpha\) test based on
\(Z\) can attain the target minimum power if this condition fails.
Solving this inequality for either sample size gives the following requirements.

\begin{theorem}[Minimum sample size requirements]
\label{thm:main-second-step}
Under the specified joint normal model (\ref{eq:joint-normal}), suppose that \(V_R>0\),
\(V_O>0\) and \(V_\perp\ge0\).

\textnormal{(i)} For a given trial sample size \(n\ge1\), let
\(L_n=[(z_{1-\alpha}+z_{1-\beta})^2-n\Delta^2/V_R]_+\). With
\(m=0\) denoting a trial-only analysis, the minimum required
observational sample size is
\[
m_O^{\mathrm{req}}(n)=
\begin{cases}
	0,
	& L_n=0,\\[4pt]
	\displaystyle
	\left\lceil
	\frac{V_O}{q_C^2/L_n-V_\perp/n}
	\right\rceil,
	& L_n>0,\quad q_C^2>L_nV_\perp/n,\\[8pt]
	\infty,
	& L_n>0,\quad q_C^2\le L_nV_\perp/n.
\end{cases}
\]
Here, \(m_O^{\mathrm{req}}(n)=\infty\) means that no finite observational
sample size attains the target minimum power $1-\beta$.

\textnormal{(ii)} For a given observational sample size \(m\ge1\), the minimum
required trial sample size \(n_R^{\mathrm{req}}(m)\) is the smallest
positive integer satisfying \eqref{eq:design-power-criterion}. If
\(V_\perp=0\), it is
\[
n_R^{\mathrm{req}}(m)=\max\left\{1,
\left\lceil\frac{V_R}{\Delta^2}
\left[(z_{1-\alpha}+z_{1-\beta})^2-\frac{mq_C^2}{V_O}\right]_+
\right\rceil\right\}.
\]
If \(V_\perp>0\), it is
\begin{equation}
\label{eq:minimum-rct-size}
\begin{split}
n_R^{\mathrm{req}}(m)
&=\Bigg\lceil\frac{V_Rm}{2\Delta^2V_O}\Bigg[
\frac{V_O}{m}(z_{1-\alpha}+z_{1-\beta})^2
-\frac{\Delta^2V_\perp}{V_R}-q_C^2\\
&\quad{}+\left[
\left\{\frac{\Delta^2V_\perp}{V_R}+q_C^2
-\frac{V_O}{m}(z_{1-\alpha}+z_{1-\beta})^2\right\}^2
+\frac{4\Delta^2V_OV_\perp}{V_Rm}(z_{1-\alpha}+z_{1-\beta})^2
\right]^{1/2}
\Bigg]\Bigg\rceil.
\end{split}
\end{equation}
\end{theorem}

Part (i) addresses observational supplementation when the trial size \(n\) is fixed. If the trial alone is underpowered, \(L_n>0\) is the additional squared separation needed to attain the target minimum power. The transformed observational contrast supplies squared separation \(q_C^2/(V_O/m+V_\perp/n)\). Although positive whenever \(q_C>0\), this term may not reach \(L_n\). Increasing \(m\) reduces \(V_O/m\), while \(V_\perp/n\) remains unchanged. When \(V_\perp>0\), the observational term approaches \(nq_C^2/V_\perp\) as \(m\to\infty\). A finite observational sample suffices if and only if this limit strictly exceeds \(L_n\). At equality, the target power is approached as \(m\to\infty\) but is never attained for finite \(m\). When \(V_\perp=0\), any \(q_C>0\) permits the target to be attained with a sufficiently large finite observational sample.

Part (ii) addresses randomized recruitment when an observational sample of size \(m\) is available. The required trial size is finite and no greater than the trial-only requirement, since the trial contribution \(n\Delta^2/V_R\) alone eventually meets the power criterion. To determine how far observational supplementation can reduce randomized recruitment, we consider the trial requirement as \(m\to\infty\). When \(V_\perp>0\), equation (\ref{eq:design-power-criterion}) shows that the squared separation approaches \(n(\Delta^2/V_R+q_C^2/V_\perp)\) for fixed \(n\). Consequently, every sample size pair attaining the target must satisfy
$
n\ge
\frac{(z_{1-\alpha}+z_{1-\beta})^2}
{\Delta^2/V_R+q_C^2/V_\perp}.
$
The inequality is strict when \(q_C>0\) and \(m\) is finite. For large \(m\), this bound approximates the required trial size, quantifying the randomized recruitment still needed with abundant observational data. When \(V_\perp=0\) and \(q_C>0\), the observational squared separation \(mq_C^2/V_O\) in (\ref{eq:design-power-criterion}) grows without bound with \(m\), so any fixed positive trial size can attain the target power with a sufficiently large observational sample under the specified joint normal model.

This contrast between \(V_\perp=0\) and \(V_\perp>0\) in parts (i) and (ii) reflects the role of standardization over trial covariates. Notice that when the trial outcome has positive residual variance, \(V_\perp=0\) holds if and only if \(V_T=0\), meaning that \(\tau_O(X)\) is constant on the trial support; standardization then introduces no sampling variability, so a sufficiently large observational sample can drive the observational variance to zero. When \(V_T>0\), however, even exact knowledge of \(\tau_O(x)\) still requires trial covariates to estimate the target population average, leaving an irreducible standardization uncertainty that increasing \(m\) cannot eliminate.

\begin{remark}[Conditional treatment effect transportability]
\label{rem:common-cate-design}
To illustrate the role of trial standardization, suppose, in addition to Assumptions~\ref{ass:identification}
and~S1, that strong ignorability holds
in the observational study and that
\(\tau_O(X)=\tau_R(X)=\tau(X)\) on the covariate support.
Treating these restrictions as known gives
 \(\mathcal B=\{0\}\). Then
\(C_T=V_T=\operatorname{var}_1\{\tau(X)\}\) and
\(0\le V_T\le V_R\). Under the joint normal approximation, the test in Theorem~\ref{lem:hybrid-test} reduces to a Wald test based on \(\widehat\tau_{\mathrm{opt}}=(1-\lambda_O^*)\widehat\tau_R+\lambda_O^*\widehat\tau_O\), where \(\lambda_O^*=m(V_R-V_T)/\{nV_O+m(V_R-V_T)\}\). Its variance is approximated by
\begin{equation}
\label{eq:common-cate-variance}
\operatorname{var}(\widehat\tau_{\mathrm{opt}})
\approx\frac{V_T}{n}+\frac{V_R-V_T}{n+m(V_R-V_T)/V_O}.
\end{equation}
The first term reflects uncertainty in averaging the common conditional effect over the trial covariates and cannot be reduced by increasing \(m\). Observational data reduce the second term, contributing the equivalent of \(m(V_R-V_T)/V_O\) trial participants to this component. When \(V_T>0\), a sufficiently large observational sample gives
$
n_R^{\mathrm{req}}(m)
\approx
\frac{(z_{1-\alpha}+z_{1-\beta})^2V_T}{\Delta^2}.
$
Compared with the trial-only requirement \((z_{1-\alpha}+z_{1-\beta})^2V_R/\Delta^2\), this corresponds to retaining a fraction \(V_T/V_R\) of randomized recruitment. Thus, heterogeneity in the common conditional treatment effect limits the reduction in trial recruitment even when the discrepancy is known to be zero.
\end{remark}
The proof of Theorem~\ref{thm:main-second-step} and the derivation of this special case are given in
Section~S1.2 of the Supplementary Material.

\section{Interpretable design inputs and calibration}
\label{sec:design-inputs}
\label{sec:main-inputs}

\subsection{Design inputs under homogeneous contrasts}
\label{sec:score-calibration}

The power and sample size calculations in section \ref{sec:power-requirements} require describing \(V_R,V_T,C_T,V_O\). Under homogeneous contrasts, these components can be expressed by residual outcome variation, treatment allocation and covariate overlap.
For continuous outcomes, consider
\begin{equation}
\label{eq:score-outcome-model}
E(Y\mid X,A,S=1)=g_1(X)+A\tau_R(X),\qquad
E(Y\mid X,A,S=0)=g_0(X)+A\tau_O(X),
\end{equation}
where \(g_1,g_0\) are square-integrable baseline functions. For simplicity, assume a common conditional residual variance,
\(\operatorname{var}(Y\mid X,A,S=s)=\sigma^2>0\) for \(s=0,1\).
Under homogeneous contrasts, \(\tau_R(X)=\tau_R\) and
\(\tau_O(X)=\tau_O\).
The influence-function representations in
Section~\ref{sec:estimation-details}  give
\begin{equation}
\label{eq:homogeneous-design-variance}
V_R=\frac{\sigma^2}{\pi_R(1-\pi_R)},\qquad
V_T=C_T=0,\qquad
V_O=\sigma^2E_0\left[\frac{r(X)^2}{e_0(X)\{1-e_0(X)\}}\right].
\end{equation}
Thus, \(\sigma^2\) and the trial allocation \(\pi_R\) determine \(V_R\). The observational component \(V_O\) additionally depends on the density ratio \(r(X)\) for standardization to the trial population, the propensity score \(e_0(X)\) for treatment weighting within the observational population, and their association. In particular, covariate profiles receiving large standardization weights may also have poor treatment overlap. The density ratio \(r(X)\) and propensity score \(e_0(X)\) are commonly modeled using linear predictors on the log and logit scales, respectively. However, specific information about the regression coefficients and the full covariate distribution is often unavailable at the design stage. The Lyapunov central limit theorem provides a basis for approximating the distribution of a scalar linear combination of covariates, as used in the power and sample size calculations of
\citet{liu2026sample}, \citet{cui2026mediation} and  \citet{zhu2026power}.
We extend this scalar approximation approach to the joint distribution of the source score \(G_1(X)=\log r(X)\) and treatment score \(G_2(X)=\operatorname{logit}e_0(X)\). The observational variance can be written as
\[
\frac{V_O}{\sigma^2}
=E_0\left[\exp(2G_1)\{2+\exp(G_2)+\exp(-G_2)\}\right],
\] so its calculation requires only the joint distribution of these two scores. The following proposition establishes their joint normal limit under a Lyapunov condition.
\begin{proposition}
\label{prop:score-normal-moments}
Suppose that \(G_{1,p}=a_{0,p}+\sum_{j=1}^{p}a_{pj}X_{pj}\) and \(G_{2,p}=\mu_{A,p}+\sum_{j=1}^{p}d_{pj}X_{pj}\), where the covariates \(X_{p1},\ldots,X_{pp}\) are independent, with mean zero and variance one. Assume that, as \(p\to\infty\), \(a_{0,p}\to\mu_S\), \(\mu_{A,p}\to\mu_A\), and
\[
\Omega_p=\sum_{j=1}^{p}
\begin{pmatrix}
a_{pj}^{2}&a_{pj}d_{pj}\\
a_{pj}d_{pj}&d_{pj}^{2}
\end{pmatrix}
\longrightarrow
\Omega=\begin{pmatrix}v_S&c\\c&v_A\end{pmatrix},
\]
where \(\Omega\) is finite and positive semidefinite, with limiting score variances
\(v_S\) and \(v_A\) and  their covariance \(c\). Suppose also that \(\sum_{j=1}^{p}(a_{pj}^{2}+d_{pj}^{2})^{1+\delta/2}E_{0,p}(|X_{pj}|^{2+\delta})\to0\) for some \(\delta>0\).
Then
\begin{equation}
\label{eq:working-score-law}
\begin{pmatrix}G_{1,p}\\G_{2,p}\end{pmatrix}
\rightsquigarrow
N_2\!\left[\begin{pmatrix}\mu_S\\\mu_A\end{pmatrix},\Omega\right].
\end{equation}
\end{proposition}

The proof, based on the Lyapunov central limit theorem and the Cramér–Wold device, is given in Section~S3.2 of the Supplementary Material. For the design calculation, we use the limiting bivariate normal law as a working distribution for \((G_1,G_2)\) in the observational distribution. Since \(r(X)\) is a density ratio, \(E_0\{\exp(G_1)\}=1\); under the normal working distribution, this identity gives \(\mu_S=-v_S/2\). When both source-score and treatment-score variances are positive, write \(c=\rho_{ST}(v_Sv_A)^{1/2}\), with\(\rho_{ST}=\operatorname{cor}_0(G_1,G_2)\) denoting the correlation between the two scores.

\textbf{Calibration of the source-score $G_1(X)$.}
The source score  describes how the relative prevalence of a covariate
profile differs between the trial and observational populations. As in existing power and sample size methods \citep{liu2026sample,zhu2026power}, we
summarize the similarity between their covariate distributions by the
Bhattacharyya coefficient
\(\phi_S=\int(dP_1^X\,dP_0^X)^{1/2}=E_0\{r(X)^{1/2}\}\).
This coefficient lies in \((0,1]\), equals one if and only if the distributions coincide, and takes smaller values when their overlap is weaker. It measures similarity
between the entire distributions, capturing differences beyond their means. Under the Gaussian working distribution,
\(\phi_S=\exp(-v_S/8)\), so \(v_S=-8\log\phi_S\) and
\(E_0\{r(X)^2\}=\phi_S^{-8}\). Thus, \(\phi_S\) determines the
source-score distribution and the second moment of the standardization
weights.

\textbf{Calibration of the treatment-score $G_2(X)$.}
The observational treated proportion
\(\pi_O=\operatorname{pr}(A=1\mid S=0)\) describes overall treatment
allocation but does not determine how propensities vary across covariate
profiles. We similarly specify the Bhattacharyya coefficient
\(\phi_A
=\int\left(dP_0^{X\mid A=1}\,dP_0^{X\mid A=0}\right)^{1/2},
\) between the covariate distributions of treated and untreated
observational participants. Smaller values indicate weaker treatment
overlap. Bayes' formula gives
\begin{equation}
\label{eq:treatment-overlap-calibration}
\pi_O=E_0\{\operatorname{expit}(G_2)\},\qquad
\phi_A=
\frac{E_0\!\left[\{\operatorname{expit}(G_2)
(1-\operatorname{expit}(G_2))\}^{1/2}\right]}
{\{\pi_O(1-\pi_O)\}^{1/2}}.
\end{equation}
Under the Gaussian working distribution \(G_2\sim N(\mu_A,v_A)\), these equations uniquely determine \((\mu_A,v_A)\) from \(\pi_O\in(0,1)\) and \(\phi_A\in(0,1]\). They involve one-dimensional Gaussian integrals and can be solved numerically. When \(\phi_A=1\), the propensity is constant across covariate profiles, giving \(v_A=0\) and \(\mu_A=\operatorname{logit}\pi_O\).

\textbf{Calibration of the score association $\rho_{ST}$.}
The preceding inputs determine the marginal score distributions, but
evaluating \(V_O\) also requires their association. Instead of specifying
\(\rho_{ST}\) directly, we may specify \(\pi_{OR}=E_1\{e_0(X)\}\),
the expected treated proportion if the trial population were subject to
the observational treatment mechanism. This differs from the
investigator-controlled trial allocation \(\pi_R\). Since
\(\pi_{OR}-\pi_O=\operatorname{cov}_0\{r(X),e_0(X)\}\), a value
\(\pi_{OR}>\pi_O\) indicates that covariate profiles more prevalent in
the trial population tend to have higher observational treatment
propensities. $\pi_{OR}$ can be informed by the information on routine treatment use among patients representative of the trial population. Under the joint Gaussian working distribution,
\begin{equation}
\label{eq:target-treatment-calibration}
\pi_{OR}
=E_{Z\sim N(0,1)}\left[
\operatorname{expit}
\{\mu_A+\rho_{ST}(v_Sv_A)^{1/2}+v_A^{1/2}Z\}\right].
\end{equation}
For \(v_Sv_A>0\), this expression is strictly increasing in
\(\rho_{ST}\). Setting \(\rho_{ST}=-1\) and \(1\) determines the
compatible range of \(\pi_{OR}\), within which each value determines a
unique correlation; \(\pi_{OR}=\pi_O\) corresponds to zero correlation.
If either score variance is zero, compatibility requires
\(\pi_{OR}=\pi_O\), and no correlation input is needed.

\textbf{Evaluation of the observational variance.}
The calibrated joint Gaussian distribution gives
\begin{equation}
\label{eq:os-residual-calibration}
V_O=2\sigma^2\exp(v_S)
\left[1+\exp(v_A/2)
\cosh\{\mu_A+2\rho_{ST}(v_Sv_A)^{1/2}\}\right].
\end{equation}
When the source covariate distributions
coincide and the observational propensity is constant, this reduces to
\(V_O=\sigma^2/\{\pi_O(1-\pi_O)\}\).
The calibration identities, uniqueness results and variance calculation
are established in Section~S3.3 of
the Supplementary Material.
Together with \(\sigma^2\) and \(\pi_R\), compatible inputs
\(\phi_S,\pi_O,\phi_A,\pi_{OR}\) therefore determine all four covariance components under homogeneous contrasts. Pilot studies can inform these inputs, with uncertainty examined through sensitivity analysis.

\subsection{Design inputs under heterogeneous contrasts}
\label{sec:interaction-inputs}

The design effect \(\Delta\) alone does not describe heterogeneity of conditional contrasts $\tau_R(X)$ and $\tau_O(X)$. Under \eqref{eq:score-outcome-model}, this variation contributes
to the covariance components through
\begin{equation}
\label{eq:design-variance-decomposition}
V_R=\frac{\sigma^2}{\pi_R(1-\pi_R)}
+\operatorname{var}_1\{\tau_R(X)\},\quad
V_T=\operatorname{var}_1\{\tau_O(X)\},\quad
C_T=\operatorname{cov}_1\{\tau_R(X),\tau_O(X)\}.
\end{equation}
The expression for \(V_O\) remains unchanged as in
\eqref{eq:homogeneous-design-variance}. Thus, heterogeneous contrasts
require additional inputs describing their variation and association
in the trial population.

Direct specification of the contrast variances can be challenging at the design stage. We therefore use interaction partial \(R^2\) values as more interpretable inputs for calibration. Within each data source, consider the population least-squares fit of a reduced outcome model allowing arbitrary square-integrable covariate main effects and a constant treatment coefficient. The full model additionally allows the treatment coefficient to vary with covariates. Define \(R_R^2,R_O^2\in[0,1)\) as one minus the ratio of the full-model residual variance to the reduced-model residual variance in the trial and observational populations, respectively. For example, \(R_R^2=0.02\) means that allowing treatment-effect modification explains a further \(2\%\) of the outcome variation remaining after adjustment for covariate main effects and a constant treatment effect.

\textbf{Calibration of trial contrast variation $V_R$.} Under trial randomization, $
R_R^2
=
\frac{\pi_R(1-\pi_R)\operatorname{var}_1\{\tau_R(X)\}}
{\sigma^2+\pi_R(1-\pi_R)\operatorname{var}_1\{\tau_R(X)\}}.
$
Consequently,
\begin{equation}
\label{eq:rct-heterogeneity-calibration}
\operatorname{var}_1\{\tau_R(X)\}
=\frac{\sigma^2}{\pi_R(1-\pi_R)}\frac{R_R^2}{1-R_R^2},
\qquad
V_R=\frac{\sigma^2}{\pi_R(1-\pi_R)(1-R_R^2)}.
\end{equation}
Thus, \(\sigma^2,\pi_R,R_R^2\) determine the trial variance component. Setting \(R_R^2=0\) recovers the homogeneous-contrast expression.

\textbf{Calibration of observational contrast variation $V_T$.} The input \(R_O^2\) is defined in the observational population, whereas \(V_T\) is the contrast variance in the trial population. To relate these quantities, we extend the bivariate Gaussian working model for \((G_1(X),G_2(X))^{\mathsf T}\) in the observational population (\(S=0\)) to include the conditional contrasts \(\tau_R(X)\) and \(\tau_O(X)\). Under this joint Gaussian model, reweighting by \(r(X)=\exp\{G_1(X)\}\) shifts the means but preserves the variances. Consequently,
$
V_T=\operatorname{var}_1\{\tau_O(X)\}
=\operatorname{var}_0\{\tau_O(X)\},
$
so \(V_T\) can be calibrated using quantities defined in the observational population.

The relationship between \(R_O^2\) and this variance also depends on how the observational contrast varies with treatment propensity. When \(v_A>0\) and \(R_O^2>0\), we therefore specify \(\rho_{OT}=\operatorname{cor}_0\{\tau_O(X),G_2(X)\}\). Given the treatment-score distribution calibrated from \(\pi_O,\phi_A\), the inputs \(\sigma^2,R_O^2,\rho_{OT}\) determine \(V_T\). When the observational propensity is constant, the calibration simplifies to
$
V_T=\frac{\sigma^2R_O^2}
{\pi_O(1-\pi_O)(1-R_O^2)},
$
without requiring \(\rho_{OT}\). When \(R_O^2=0\), \(V_T=0\), and this correlation is also unnecessary. The supporting Gaussian limit and moment results are given in Proposition~S2, and the calibration formulas and derivations in Section~S3.3 of the Supplementary Material.

\textbf{Calibration of the contrast association $C_T$.} Given the marginal contrast variances, we specify \(\rho_\tau=\operatorname{cor}_1\{\tau_R(X),\tau_O(X)\}\) when both contrasts are heterogeneous. This correlation describes whether covariate profiles with larger trial contrasts also have larger observational contrasts. Since \(\operatorname{var}_1\{\tau_R(X)\}=R_R^2V_R\),
\begin{equation}
\label{eq:shared-target-calibration}
C_T=\rho_\tau\{\operatorname{var}_1\{\tau_R(X)\}V_T\}^{1/2}
=\rho_\tau(R_R^2V_RV_T)^{1/2}.
\end{equation}
These inputs also give $V_\perp=V_T-\frac{C_T^2}{V_R}=V_T(1-\rho_\tau^2R_R^2).$
If either contrast is constant, \(C_T=0\) and \(V_\perp=V_T\), and no correlation input is needed. The correlations \(\rho_{ST},\rho_{OT}\) and \(\rho_\tau\), specified separately, can hold simultaneously under the joint Gaussian working model; details are given in Section~S3.3 of the Supplementary Material.

\textbf{Design specification.}
Table~\ref{tab:main-primitive-inputs} summarizes the design inputs. Pilot studies with comparable
outcomes and covariates can inform the interaction partial \(R^2\) values
and contrast correlations. Together with the design effect,
significance level, target power and prespecified discrepancy interval,
the calibrated covariance components determine the minimum observational
or randomized sample size through Theorem~\ref{thm:main-second-step}.

\begin{table}[H]
\centering
\caption{Design inputs for continuous outcomes. Heterogeneity inputs are
added when \mbox{applicable.}}
\label{tab:main-primitive-inputs}
\smallskip
\small
\setlength{\tabcolsep}{3pt}
\renewcommand{\arraystretch}{1.12}
\begin{tabular*}{\linewidth}{@{\extracolsep{\fill}}>{\raggedright\arraybackslash}p{.13\linewidth}>{\raggedright\arraybackslash}p{.42\linewidth}>{\raggedright\arraybackslash}p{.39\linewidth}@{}}
\toprule
\textbf{Input} & \textbf{Interpretation} & \textbf{Role in the calculation}\\
\midrule
\addlinespace[2pt]
\multicolumn{3}{@{}l}{\itshape Design objective}\\
\(\alpha,1-\beta\) & One-sided significance level and target power & Required separation\\
\(\Delta\) & Trial effect used for planning & Alternative separation\\
\(n\) or \(m\) & Given randomized or observational sample size & Determines which sample size is calculated\\
\(\mathcal B=[\underline b,\overline b]\) & 	Prespecified interval for the average discrepancy & Test calibration and minimum power\\
\addlinespace[2pt]
\multicolumn{3}{@{}l}{\itshape Common inputs}\\
\(\pi_R,\sigma^2\) & Trial allocation and common conditional residual variance & Calibrate \(V_R\) and \(V_O\)\\
\(\pi_O,\phi_A\) & Observational treated proportion and treatment overlap & Calibrate the treatment-score distribution\\
\(\phi_S\) & Similarity between trial and observational covariate distributions & Calibrates the source-score distribution\\
\(\pi_{OR}\) & Expected treatment proportion in the trial population under the observational treatment mechanism  & Calibrates score association when \(v_Sv_A>0\)\\
\addlinespace[2pt]
\multicolumn{3}{@{}l}{\itshape Heterogeneity inputs}\\
\(R_R^2\) & Trial interaction partial \(R^2\) & Calibrates \(V_R\)\\
\(R_O^2\) & Observational interaction partial \(R^2\) & Calibrates \(V_T\)\\
\(\rho_{OT}\) & Observational contrast--treatment-score correlation & Calibrates \(V_T\) when \(v_A>0\) and \(R_O^2>0\)\\
\(\rho_\tau\) & Contrast correlation in the trial population & Calibrates \(C_T\) when both contrasts are heterogeneous\\
\bottomrule
\end{tabular*}
\end{table}

\FloatBarrier
\section{Numerical results}
\subsection{Simulation studies}
\label{sec:simulation-settings}

We conduct simulation studies to address five questions: (a) whether the
proposed sample size calculations deliver the target power with type I
error close to its nominal level when either the RCT or the observational sample
size is given; (b) when observational supplementation can compensate for
an underpowered RCT and when the target remains unattainable; (c) how
ignoring discrepancy affects type I error and power; (d) how covariate
overlap and heterogeneity in the trial effect and observational contrast
influence sample size requirements; and (e) how the design calculations
perform with mixed continuous and discrete covariates.

We generate independent RCT and observational samples of sizes \(n\) and \(m\),
with \(X\mid S=1\sim N_{10}(0,\Sigma)\) and
\(X\mid S=0\sim N_{10}(-\eta,\Sigma)\), where
\(\Sigma_{jk}=0.3^{|j-k|}\). Treatment is randomized with probability
\(\pi_R=0.5\) in the RCT. In the observational data,
\(e_0(X)=\operatorname{expit}(a_0+a^{\mathsf T}X)\), with \(a_0\)
chosen so that \(E_0\{e_0(X)\}=0.5\). The source and observational study
treatment overlaps are \(\phi_S=0.9249\) and \(\phi_A=0.9275\), with
\(\pi_{OR}=0.5378\). Outcomes follow
\[
\begin{aligned}
Y&=g^{\mathsf T}X+A\{\tau_R+\beta_R^{\mathsf T}X\}+\epsilon_R,
&&S=1,\\
Y&=g^{\mathsf T}X+A\{\tau_R+b+\beta_O^{\mathsf T}X\}+\epsilon_O,
&&S=0,
\end{aligned}
\]
where the errors are independent standard normal variables, independent
of covariates and treatment. Thus, the RCT average treatment effect is
\(\tau_R\), and the trial-standardized observational study contrast is \(\tau_R+b\).
The interaction coefficients are calibrated to \(R_R^2=R_O^2=0.05\),
\(\rho_{OT}=0.5\) and \(\rho_\tau=0.8\). Coefficient specifications and calibration details are provided in
Section~S4.2 of the Supplementary Material. Unless explicitly varied, these
inputs remain fixed, with discrepancy interval
\(\mathcal B=[-W/2,W/2]\), width \(W=0.1\), design alternative
\(\Delta=0.3\), significance level \(\alpha=0.05\) and target minimum power
\(0.80\). Required sample sizes are calculated before simulation using results in
Section~\ref{sec:power-requirements}.

We use the AIPW estimators in Section~\ref{sec:estimation-details}, fitting
linear outcome regressions separately by source and treatment arm, and
logistic models for observational study treatment and source membership. Nuisance functions are fitted to the full samples, as justified under the conditions in
Section~S4.3 of the Supplementary Material, and the joint covariance is estimated from empirical influence-function contributions. All methods are evaluated on the same simulated samples, with the RCT-only test as a benchmark. All designs use 2000 repetitions. We evaluate type I
error at \(\tau_R=0\) and power at \(\tau_R=\Delta\), for
\(b\in\{-W/2,0,W/2\}\). In these settings, the least favourable
null and alternative occur at \(b=W/2\) and \(b=-W/2\), respectively.

\noindent\textit{(a) Accuracy of the sample size calculations.}
We first assess whether the prospectively calculated sample sizes
deliver the target minimum power with type I error control
when the size of one source is fixed. Under the baseline setting,
we calculate the required observational sample size for
\(n\in\{100,150,200,250\}\), and the required randomized sample size
for \(m\in\{250,500,1000,2000\}\).

\begin{table}[H]
\centering
\caption{Empirical type I error and power at the calculated sample sizes.}
\label{tab:simulation-sample-size}
\smallskip
\small
\setlength{\tabcolsep}{3pt}
\renewcommand{\arraystretch}{1.12}
\begin{tabular*}{\linewidth}{@{\extracolsep{\fill}}rrrrrr@{}}
\toprule
\(n\) & \(m\) & \(b=-0.05\) & \(b=0\) & \(b=0.05\) & RCT-only\\
\midrule
\multicolumn{6}{@{}l}{(A) given \(n\), calculate \(m\)}\\
100 & 1526 & 0.7 / 78.3 & 2.2 / 87.9 & 5.2 / 94.0 & 6.4 / 44.8\\
150 & 930 & 2.6 / 81.6 & 4.7 / 87.7 & 7.1 / 92.6 & 7.7 / 60.5\\
200 & 549 & 2.5 / 80.3 & 3.7 / 84.7 & 6.0 / 88.4 & 5.3 / 66.7\\
250 & 231 & 3.9 / 80.8 & 4.8 / 84.1 & 6.2 / 85.9 & 5.5 / 76.1\\
\midrule
\multicolumn{6}{@{}l}{(B) given \(m\), calculate \(n\)}\\
247 & 250 & 3.1 / 80.1 & 3.5 / 82.7 & 4.7 / 85.2 & 4.7 / 74.2\\
208 & 500 & 2.5 / 81.8 & 3.5 / 85.6 & 5.3 / 89.4 & 5.8 / 69.8\\
143 & 1000 & 1.3 / 77.9 & 2.9 / 86.7 & 5.1 / 92.1 & 5.5 / 55.0\\
80 & 2000 & 0.6 / 78.1 & 2.3 / 88.1 & 5.3 / 95.0 & 8.8 / 42.1\\
\bottomrule
\end{tabular*}
\begin{tabnote}
Entries are type I error / power, expressed as percentages. The least
favourable discrepancies are \(b=0.05\) under the null and \(b=-0.05\)
under the alternative. RCT-only results do not depend on \(b\).
Monte Carlo standard errors are at most 1.12 percentage points.
\end{tabnote}
\end{table}

Table~\ref{tab:simulation-sample-size} shows that the calculated sample
sizes achieve empirical power close to the  80\% target at the least favourable discrepancy $b=-0.05$,
with substantial gains over the RCT-only test. Because the design controls this worst-case performance, it is conservative at other discrepancy values in \(\mathcal B\), delivering power above 80\% while keeping type I error controlled at the nominal level.

\noindent\textit{(b) Limits of observational supplementation.}
As illustrated in Section \ref{sec:power-requirements}, Observational supplementation may improve power without making the
target attainable. To examine this limitation, we fix \(n=200\),
increase \(W\) to \(0.25\) and retain the remaining baseline inputs.
These inputs give positive additional separation, \(q_C=0.0367\), but
the theoretical limit of the minimum power as \(m\to\infty\) is
74.84\% under the normal approximation in
Section~\ref{sec:power-requirements}. Thus, for this trial size and discrepancy interval, observational data can
improve minimum power, but can not attain the 80\% target minimum power.

\begin{table}[H]
\centering
\caption{Empirical type I error and power as the observational sample size increases,
with \(n=200\) and \(W=0.25\).}
\label{tab:simulation-os-limits}
\smallskip
\small
\setlength{\tabcolsep}{3pt}
\renewcommand{\arraystretch}{1.12}
\begin{tabular*}{\linewidth}{@{\extracolsep{\fill}}rrrr@{}}
\toprule
\(m\) & \(b=-0.125\) & \(b=0\) & \(b=0.125\)\\
\midrule
250 & 4.3 / 66.6 & 4.7 / 69.3 & 5.4 / 71.5\\
500 & 3.8 / 67.0 & 4.4 / 71.2 & 5.3 / 74.6\\
1000 & 2.5 / 67.6 & 3.8 / 74.9 & 5.6 / 80.0\\
2000 & 1.4 / 68.5 & 2.5 / 78.9 & 5.7 / 87.3\\
5000 & 0.4 / 70.1 & 1.6 / 87.3 & 5.1 / 95.3\\
10000 & 0.2 / 71.5 & 0.8 / 92.1 & 5.3 / 98.6\\
\bottomrule
\end{tabular*}
\begin{tabnote}
Entries are type I error / power, expressed as percentages. The least
favourable discrepancies are \(b=0.125\) under the null and
\(b=-0.125\) under the alternative. RCT-only type I error and power are
5.3\% and 66.7\%, respectively, for every configuration. Monte Carlo
standard errors are at most 1.12 percentage points.
\end{tabnote}
\end{table}

As shown in Table~\ref{tab:simulation-os-limits}, least-favourable empirical power increases with $m$ from 66.6\% to 71.5\% (compared with 66.7\% for the RCT-only test) but remains below the 80\% target, consistent with the 74.84\% theoretical ceiling established in Section~\ref{sec:power-requirements}, while empirical type I error remains close to the 5\% nominal level.

\noindent\textit{(c) Type I error when discrepancy is ignored.}
We next examine the consequences of ignoring discrepancy, that is, falsely assuming $b=0$ when the true discrepancy is nonzero. We compare the proposed test calibrated to \(\mathcal B=[-0.125,0.125]\) with a naive
minimum-variance linear combination that wrongly assumes \(b=0\). Retaining
the remaining baseline inputs, we calculate the required trial size using
the proposed test for each \(m\in\{250,500,1000,2000\}\), targeting
80\% least favourable power. We evaluate the empirical type I error at \(\tau_R=0\) with true discrepancy \(b=0.125\), and empirical power at \(\tau_R=0.3\) with \(b=-0.125\), corresponding to the least favourable null and alternative values in \(\mathcal B\).

\begin{table}[H]
\centering
\caption{Empirical type I error and power with and without discrepancy
calibration at the calculated RCT sample sizes, with \(W=0.25\).}
\label{tab:simulation-ignore-discrepancy}
\smallskip
\small
\setlength{\tabcolsep}{3pt}
\renewcommand{\arraystretch}{1.12}
\begin{tabular*}{\linewidth}{@{\extracolsep{\fill}}rrrr@{}}
\toprule
\(n\) & \(m\) & Proposed & Naive\\
\midrule
288 & 250 & 5.7 / 79.9 & 10.8 / 81.3\\
287 & 500 & 6.5 / 80.4 & 15.5 / 84.8\\
284 & 1000 & 5.8 / 79.6 & 25.1 / 87.9\\
278 & 2000 & 5.4 / 80.2 & 41.2 / 93.5\\
\bottomrule
\end{tabular*}
\begin{tabnote}
Entries are type I error / power, expressed as percentages. Type I error
is evaluated at \(\tau_R=0,b=0.125\), and power at
\(\tau_R=0.3,b=-0.125\). Proposed allows \(b\in[-0.125,0.125]\);
Naive assumes \(b=0\). Monte Carlo standard errors are at most 1.12
percentage points.
\end{tabnote}
\end{table}

The proposed test maintains type I error close to 5\% and achieves power near the 80\% target (Table~\ref{tab:simulation-ignore-discrepancy}). In contrast, the naive test’s type I error increases with \(m\), reaching 41.2\% at \(m=2000\). As \(m\) grows, the naive test places greater weight on the biased observational contrast, so the positive discrepancy under the null leads to increasingly frequent false rejections.

\noindent\textit{(d) Effects of overlap and heterogeneity.}
We examine how covariate overlap and contrast heterogeneity affect the
amount of observational information needed to supplement a fixed trial.
We fix \(n=150\) and retain the remaining baseline inputs. First, we
vary either \(\phi_S\) or \(\phi_A\) over \(0.80,0.85,0.90,0.95\),
with observational sample sizes from 250 to 5000.

\begin{figure}[H]
\centering
\includegraphics[width=\linewidth]{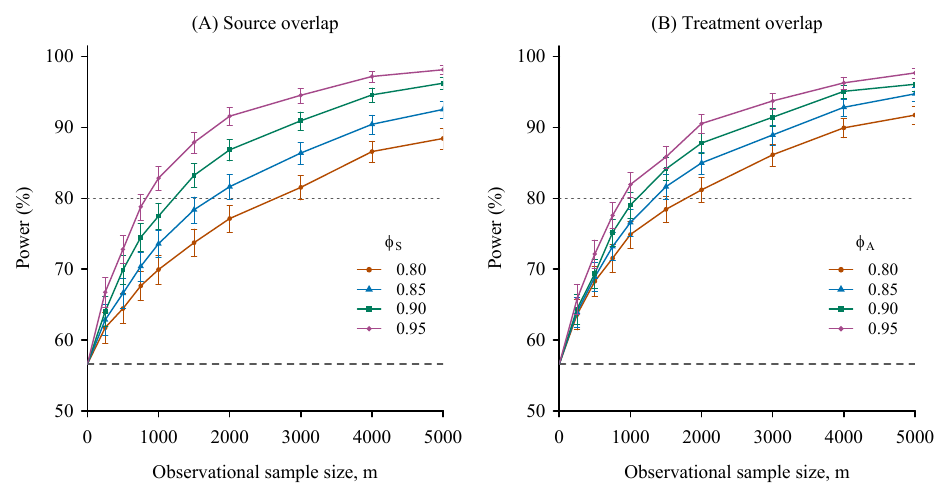}
\caption[Empirical least-favourable power versus observational sample size]{Empirical least-favourable power versus observational sample size,
with \(n=150\), \(W=0.1\), \(\Delta=0.3\) and \(b=-0.05\).
Panel (A) varies source overlap \(\phi_S\), with \(\phi_A=0.9275\);
panel (B) varies treatment overlap \(\phi_A\), with \(\phi_S=0.9249\).
Circles, triangles, squares and diamonds denote overlap values of 0.80,
0.85, 0.90 and 0.95, respectively. Solid lines join estimates from 2000
repetitions; error bars are pointwise exact 95\% binomial Monte Carlo
confidence intervals. The dashed horizontal line shows RCT-only power
(56.6\%), also used at \(m=0\); the dotted line shows the 80\% target.}
\label{fig:simulation-overlap}
\end{figure}

Better source and treatment overlap increases power at a given
observational sample size (Fig.~\ref{fig:simulation-overlap}), reflecting
greater precision from weighting, and reduces the observational sample
needed to reach the target.
We then vary either interaction partial \(R_R^2\) or \(R_O^2\) over
\(0,0.025,0.05,0.10\), keeping the other at 0.05. The interaction
coefficients are rescaled while preserving their directions, the residual
variance, and the source and treatment mechanisms.

\begin{table}[H]
\centering
\caption{Calculated observational sample sizes and empirical performance under
varying heterogeneity, with \(n=150\) and \(W=0.1\).}
\label{tab:simulation-heterogeneity}
\smallskip
\small
\setlength{\tabcolsep}{3pt}
\renewcommand{\arraystretch}{1.12}
\begin{tabular*}{\linewidth}{@{\extracolsep{\fill}}rrrrrrr@{}}
\toprule
\(R_R^2\) & \(R_O^2\) & Required \(m\) & \(b=-0.05\) & \(b=0\) & \(b=0.05\) & RCT-only\\
\midrule
\multicolumn{7}{@{}l}{(A) varying RCT heterogeneity}\\
0 & 0.05 & 746 & 2.4 / 81.7 & 3.8 / 87.2 & 6.4 / 91.4 & 6.9 / 59.4\\
0.025 & 0.05 & 861 & 1.7 / 79.8 & 3.6 / 87.1 & 6.3 / 91.6 & 7.2 / 58.9\\
0.05 & 0.05 & 930 & 1.6 / 80.4 & 3.3 / 86.7 & 5.9 / 91.7 & 6.9 / 57.8\\
0.10 & 0.05 & 1051 & 1.6 / 79.7 & 2.8 / 87.7 & 5.8 / 92.4 & 6.7 / 55.3\\
\midrule
\multicolumn{7}{@{}l}{(B) varying observational contrast heterogeneity}\\
0.05 & 0 & 696 & 1.7 / 81.8 & 3.4 / 87.2 & 6.5 / 91.9 & 6.9 / 57.8\\
0.05 & 0.025 & 819 & 1.7 / 80.8 & 3.4 / 87.3 & 6.2 / 91.8 & 6.9 / 57.8\\
0.05 & 0.05 & 930 & 1.6 / 80.4 & 3.3 / 86.7 & 5.9 / 91.7 & 6.9 / 57.8\\
0.05 & 0.10 & 1253 & 1.7 / 79.6 & 3.0 / 86.9 & 5.8 / 92.1 & 6.9 / 57.8\\
\bottomrule
\end{tabular*}
\begin{tabnote}
Entries in the discrepancy and RCT-only columns are type I error / power,
expressed as percentages. Observational sample sizes are calculated before simulation
for a target least favourable power of 80\%. The least favourable
discrepancies are \(b=0.05\) under the null and \(b=-0.05\) under the
alternative. The common baseline configuration appears in both panels
using the same simulated data and results. Monte Carlo standard errors
are at most 1.12 percentage points.
\end{tabnote}
\end{table}

Greater heterogeneity in either the trial effect or the observational contrast increases the required observational sample size (Table~\ref{tab:simulation-heterogeneity}), reflecting larger \(V_R\) and standardization variance \(V_T/n\). Across all overlap and heterogeneity configurations, the calculated sample sizes maintain empirical power near 80\% and nominal type I error.

\noindent\textit{(e) Mixed covariates.}
Additional experiments assess performance with mixed continuous and
discrete covariates, for which the Gaussian calibration is no longer
exact. The proposed test retains substantial power gains over the
RCT-only test, with empirical type I error generally close to the nominal
level and power reasonably close to the target. The settings, calibration
and results are reported in Section~S7 of the Supplementary Material.

\FloatBarrier
\subsection{Real-data-based simulations}
\label{sec:simulation-wsc}

We use the WSC data to examine how the discrepancy restriction affects sample size requirements and power under empirical distributions of covariates and outcomes. The study compared mathematics
training with a vocabulary study session using equal randomization and recorded treatment preferences
before randomization; the data are available through the
\href{https://github.com/jzangela/WSCdata}{\texttt{WSCdata}} package.
We randomly select 733 of the 2200 trial participants to form the RCT pool. Among the remaining participants, the 743 whose randomized assignment matches their pretreatment preference form a separate observational pool, mimicking preference-based treatment selection. The outcome is the mathematics post-test score. We adjust for mathematics and vocabulary pre-test scores, age, sex, college-student status, income, liking for mathematics, mathematics confidence and mathematics anxiety.

Treating these two pools as pilot data, we use the full-sample estimation procedure described in
Section~\ref{sec:simulation-settings}, with known trial allocation probability $\pi_R=0.5$. The resulting pilot trial ATE estimate and trial-standardized observational contrast are 0.700 and 1.067, respectively, giving an observed difference of 0.367.
Design inputs are calibrated from the pilot data using
Section~\ref{sec:design-inputs}, with design effect \(\Delta=0.70\),
one-sided significance level 0.05 and target power 0.80.

We consider $\mathcal B=[-0.4,0.4]$, $[-0.1,0.4]$, $[0,0.4]$ and $[0.2,0.4]$. These nested intervals share a common upper bound while progressively raising the lower bound on the discrepancy. The asymmetric intervals reflect the expectation of a positive discrepancy ($b>0$): students who prefer mathematics training may have higher unmeasured motivation or ability in mathematics, causing the observational contrast to overestimate the trial effect. For each interval, we calculate the required observational sample size at $n=175,200$ and the required trial sample size at $m=500,1000$. Each setting is evaluated over 2000 repetitions by drawing independent pairs of samples with replacement from the two pools. Nuisance functions and the joint covariance are re-estimated in each repetition, while the pilot design inputs remain fixed. In each repetition, we compare the proposed test against the trial-only test and the naive test ignoring discrepancy.

Let superscripts $p$ and $*$ denote pilot and bootstrap estimates, respectively. We evaluate type I error and power under two schemes. The first (observed discrepancy) preserves the discrepancy $0.367$ present in the WSC data: we use $(\widehat\tau_R^{\,*},\widehat\tau_O^{\,*})$ for power, and subtract the same constant $\widehat\tau_R^{\,p}$ from both estimators for type I error, centring the trial estimator at zero while leaving the difference between the two estimators unchanged.  The second (worst-case discrepancy) assesses worst-case performance over $\mathcal B$ by centring each estimator on its own pilot value and imposing specified $(\tau,b)$ via
$$  Z_R=\widehat\tau_R^{*}-\widehat\tau_R^{p}+\tau,  \qquad Z_O=\widehat\tau_O^{*}-\widehat\tau_O^{p}+\tau+b. $$
We set $(\tau,b)=(0,\overline b)$ for the worst-case null and $(\tau,b)=(\Delta,\underline b)$ for the worst-case alternative.

Table \ref{tab:wsc-fixed-n} summarizes the required observational sample sizes for fixed trial sizes. Under $\mathcal B=[-0.4,0.4]$, the allowed discrepancy is wide enough to mask the observational signal, so the proposed test reduces to the trial-only test and no finite observational sample can attain the 80\% target. As $\mathcal B$ narrows, more observational signal survives worst-case discrepancy adjustment, sharply reducing the required supplement, for example from 2844 to 437 at $n=175$. Whereas the trial-only test falls short of the 80\% target at both $n=175$ and $n=200$, the proposed test exceeds 80\% power at the least favourable alternative while keeping type I error near the 5\% nominal level, and achieves even higher power under the observed-discrepancy scheme because the empirical difference lies strictly inside $\mathcal B$. By contrast, although the naive test ignoring discrepancy attains the target power, it suffers from severe type I error inflation under both the observed-discrepancy and worst-case schemes, and this inflation increases with $m$ (for example, at $n=175$, rising from 16.6\% and 17.5\% at $m=437$ to 68.7\% and 75.6\% at $m=2844$, respectively).

\begin{table}[H]
\centering
\caption{Real-data-based simulations at the calculated observational sample sizes.}
\label{tab:wsc-fixed-n}
\smallskip
\footnotesize
\setlength{\tabcolsep}{3pt}
\renewcommand{\arraystretch}{1.12}
\begin{tabular*}{\linewidth}{@{\extracolsep{\fill}}lrrrrrrr@{}}
\toprule
\(\mathcal B\) & \(n\) & \shortstack{Required\\\(m\)} &
\shortstack{Proposed:\\observed\\discrepancy} &
\shortstack{Proposed:\\worst-case\\discrepancy} &
\shortstack{Ignoring bias:\\observed\\discrepancy} &
\shortstack{Ignoring bias:\\worst-case\\discrepancy} &
RCT-only\\
\midrule
\([-0.1,0.4]\) & 175 & 2844
& 4.7 / 99.2 & 6.1 / 84.2 & 68.7 / 100.0 & 75.6 / 99.8 & 6.4 / 75.1\\
\([-0.1,0.4]\) & 200 & 951
& 5.3 / 92.0 & 5.5 / 82.2 & 26.9 / 99.7 & 30.2 / 96.0 & 6.2 / 78.5\\
\([0,0.4]\) & 175 & 1232
& 4.8 / 96.2 & 5.5 / 84.8 & 35.2 / 100.0 & 39.5 / 98.7 & 6.4 / 75.1\\
\([0,0.4]\) & 200 & 417
& 5.8 / 88.1 & 6.2 / 81.8 & 16.4 / 97.1 & 17.6 / 91.4 & 6.2 / 78.5\\
\([0.2,0.4]\) & 175 & 437
& 5.7 / 89.1 & 6.5 / 84.7 & 16.6 / 96.6 & 17.5 / 93.9 & 6.4 / 75.1\\
\([0.2,0.4]\) & 200 & 149
& 6.6 / 83.1 & 6.6 / 81.3 & 12.7 / 88.9 & 13.5 / 86.6 & 5.7 / 78.5\\
\bottomrule
\end{tabular*}
\begin{tabnote}
Entries are type I error / power, expressed as percentages.
``Observed discrepancy'' retains the difference between the bootstrap
estimates. ``Worst-case discrepancy'' imposes the upper endpoint under
the null and the lower endpoint under the alternative.
For \(\mathcal B=[-0.4,0.4]\), no finite observational sample size
attains the target at either trial size.
Monte Carlo standard errors are at most 1.12 percentage points.
\end{tabnote}
\end{table}

Table \ref{tab:wsc-fixed-m} reports the complementary trial sample size requirements for fixed observational sample sizes. Under $\mathcal B=[-0.4,0.4]$, the observational data provide no benefit and the proposed test reduces to the trial-only test, requiring $n=213$. As $\mathcal B$ narrows, the observational data become increasingly informative, reducing the required trial size to 170 at $m=500$ and to 127 at $m=1000$ under $\mathcal B=[0.2,0.4]$. Whenever the observational data contribute to the test, increasing $m$ further reduces the required trial size. Across all settings, the proposed test achieves the expected empirical type I error and power, whereas the naive test ignoring discrepancy again fails to control type I error.
\begin{table}[H]
\centering
\caption{Real-data-based simulations at the calculated trial sample sizes.}
\label{tab:wsc-fixed-m}
\smallskip
\footnotesize
\setlength{\tabcolsep}{3pt}
\renewcommand{\arraystretch}{1.12}
\begin{tabular*}{\linewidth}{@{\extracolsep{\fill}}lrrrrrrr@{}}
\toprule
\(\mathcal B\) & \(m\) & \shortstack{Required\\\(n\)} &
\shortstack{Proposed:\\observed\\discrepancy} &
\shortstack{Proposed:\\worst-case\\discrepancy} &
\shortstack{Ignoring bias:\\observed\\discrepancy} &
\shortstack{Ignoring bias:\\worst-case\\discrepancy} &
RCT-only\\
\midrule
\([-0.4,0.4]\) & 500 & 213
& 6.1 / 81.1 & 6.1 / 81.1 & 17.0 / 98.0 & 18.3 / 81.3 & 6.1 / 81.1\\
\([-0.4,0.4]\) & 1000 & 213
& 6.1 / 81.1 & 6.1 / 81.1 & 27.5 / 99.8 & 30.9 / 84.4 & 6.1 / 81.1\\
\([-0.1,0.4]\) & 500 & 207
& 5.7 / 87.8 & 5.9 / 81.7 & 16.6 / 97.8 & 17.8 / 91.2 & 5.7 / 79.6\\
\([-0.1,0.4]\) & 1000 & 200
& 5.3 / 92.8 & 5.7 / 82.2 & 28.2 / 99.8 & 31.6 / 96.4 & 6.2 / 78.5\\
\([0,0.4]\) & 500 & 198
& 5.4 / 89.2 & 5.9 / 82.6 & 17.7 / 98.1 & 19.0 / 92.7 & 5.9 / 78.5\\
\([0,0.4]\) & 1000 & 183
& 5.0 / 94.7 & 5.7 / 84.3 & 28.1 / 99.9 & 31.4 / 97.6 & 5.9 / 76.2\\
\([0.2,0.4]\) & 500 & 170
& 5.5 / 90.0 & 6.1 / 85.1 & 18.3 / 97.3 & 20.2 / 95.5 & 6.8 / 74.2\\
\([0.2,0.4]\) & 1000 & 127
& 5.0 / 94.3 & 5.9 / 87.0 & 31.4 / 99.6 & 35.1 / 98.7 & 7.8 / 64.7\\
\bottomrule
\end{tabular*}
\begin{tabnote}
Entries follow the conventions of Table~\ref{tab:wsc-fixed-n}.
Monte Carlo standard errors are at most 1.12 percentage points.
\end{tabnote}
\end{table}

\FloatBarrier
\section{Discussion}

This article characterizes when and to what extent observational data can improve prospective power and reduce randomized recruitment for the trial-population average treatment effect. Even under an optimal maximin test that strictly controls type I error over a prespecified discrepancy interval, the value of observational evidence is governed by two structural limits: the width of the allowed discrepancy and the irreducible variance from standardizing heterogeneous observational contrasts to the trial covariate distribution.
The proposed framework extends naturally to several settings developed in the Supplementary Material, including external-control designs, multiple observational sources, distinct discrepancy classes under the null and alternative hypotheses, and discrepancy-tolerance calculations for design sensitivity analysis. In practice, the discrepancy interval \(\mathcal B\) must be prespecified from subject-matter knowledge or prior evidence rather than selected after observing the trial data, and sensitivity analyses over both \(\mathcal B\) and the overlap and heterogeneity inputs remain essential when planning inputs are uncertain.

Several directions need further investigation. First, available observational data could be used not only to supplement inference, but also to guide trial recruitment rates and covariate-dependent randomization probabilities so as to maximize worst-case power across subgroups with differing observational precision and plausible bias. Second, extending the closed-form design calibration to time-to-event outcomes with censoring and to group-sequential or adaptive hybrid designs would broaden the applicability of the framework in clinical trials.

\section*{Acknowledgement}
During the preparation of this work, the authors used ChatGPT (GPT-6, OpenAI) to assist with language polishing, proof checking and code refinement. The authors reviewed and revised the resulting material and take full responsibility for the content of the article.
\section*{Supplementary material}
The supplementary material, omitted from this arXiv version, contains the estimation conditions and proofs, derivations for the design inputs, additional simulation results, and extensions to external controls and more general discrepancy classes.

\end{document}